\documentclass{SciPost}

\usepackage{xcolor}
\hypersetup{
    colorlinks,
    linkcolor={red!50!black},
    citecolor={blue!50!black},
    urlcolor={blue!80!black}
}

\usepackage[bitstream-charter]{mathdesign}
\DeclareSymbolFont{usualmathcal}{OMS}{cmsy}{m}{n}
\DeclareSymbolFontAlphabet{\mathcal}{usualmathcal}

\usepackage{amsthm}
\usepackage{mathtools}
\usepackage{booktabs}
\usepackage[shortlabels]{enumitem}
\usepackage{tikz,float}
\usepackage{pgfplots}
\pgfplotsset{compat=1.17}

\newtheorem{theorem}{Theorem}
\newtheorem{proposition}{Proposition}
\newtheorem{corollary}[proposition]{Corollary}
\newtheorem{lemma}[proposition]{Lemma}
\theoremstyle{definition}
\newtheorem{definition}[proposition]{Definition}
\theoremstyle{remark}
\newtheorem{remark}[proposition]{Remark}

\newcommand{\Sph}{\mathbb S^2}
\newcommand{\HH}{\mathcal H}
\newcommand{\dd}{\mathrm d}
\newcommand{\ii}{\mathrm i}
\newcommand{\bx}{\mathbf x}
\newcommand{\by}{\mathbf y}
\newcommand{\bq}{\mathbf q}
\newcommand{\Tr}{\operatorname{Tr}}
\newcommand{\Id}{\mathbb I}
\newcommand{\ip}[2]{\langle #1,#2\rangle}
\newcommand{\ket}[1]{|#1\rangle}
\newcommand{\bra}[1]{\langle#1|}
\newcommand{\Ld}{\mathbf L}
\newcommand{\Jl}{\mathbf J^{(\ell)}}

\fancypagestyle{SPstyle}{
\fancyhf{}
\lhead{\colorbox{scipostblue}{\bf \color{white} ~SciPost Physics Proceedings }}
\rhead{{\bf \color{scipostdeepblue} ~Submission }}

\fancyfoot[C]{\textbf{\thepage}}
}

\begin{document}

\pagestyle{SPstyle}

\begin{center}{\Large \textbf{\color{scipostdeepblue}{
Gabor transform on the two-sphere:\\ covariant positive quantization and optimal windows\\
}}}\end{center}

\begin{center}\textbf{
Romain Murenzi\textsuperscript{1$\star$},
Jean-Pierre Gazeau\textsuperscript{2,3} and
Aidan Zlotak\textsuperscript{1},
}\end{center}

\begin{center}
{\bf 1} Department of Physics, Worcester Polytechnic Institute, Worcester, MA 01609, USA
\\
{\bf 2} Universit\'e Paris Cit\'e, CNRS, Astroparticule et Cosmologie, F-75013 Paris, France
\\
{\bf 3} Faculty of Mathematics, University of Bia{\l}ystok, 15-245 Bia{\l}ystok, Poland
\\[\baselineskip]
$\star$ \href{mailto:rmurenzi@wpi.edu}{\small rmurenzi@wpi.edu}
\end{center}

\definecolor{palegray}{gray}{0.95}
\begin{center}
\colorbox{palegray}{
  \begin{tabular}{ll}
 \hspace{-11pt} \begin{minipage}{0.18\textwidth}
    \includegraphics[width=28mm]{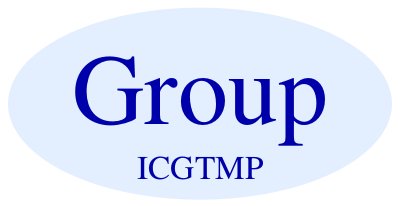}
  \end{minipage}
  &
  \begin{minipage}{0.75\textwidth}
    \begin{center}
    {\it 36th International Colloquium on Group Theoretical Methods in Physics}\\
    {\it Valladolid, 13-17 July 2026} \\
    \doi{10.21468/SciPostPhysProc.?}\\
    \end{center}
  \end{minipage}
\end{tabular}
}
\end{center}

\section*{\color{scipostdeepblue}{Abstract}}
\textbf{\boldmath{%
Spherical-harmonic modulations of rotated windows form a continuous Parseval frame on $\Lambda\times\Sph$, with $\Lambda$ labelling spherical harmonics. With matrix-valued frequency symbols, the resulting integral quantization is positive, unital and exactly $\mathrm{SO}(3)$-covariant for every window transforming by a stabilizer character. Angular momentum is then quantized exactly, while position and the Casimir operator are deformed only by constants, which measure the defects of multiplicativity of the quantization. Minimizing them is solved by the ground states of the spherical pendulum, through a Legendre--Fenchel duality refining the Narcowich--Ward inequality. Numerically, von Mises--Fisher windows come within about $1.45\%$ of the optimum at the same position fidelity.
}}

\vspace{\baselineskip}

\noindent\textcolor{white!90!black}{%
\fbox{\parbox{0.975\linewidth}{%
\textcolor{white!40!black}{\begin{tabular}{lr}%
  \begin{minipage}{0.6\textwidth}%
    {\small Copyright attribution to authors. \newline
    This work is a submission to SciPost Phys. Proc. \newline
    License information to appear upon publication. \newline
    Publication information to appear upon publication.}
  \end{minipage} & \begin{minipage}{0.4\textwidth}
    {\small Received Date \newline Accepted Date \newline Published Date}%
  \end{minipage}
\end{tabular}}
}}
}


\vspace{10pt}
\noindent\rule{\textwidth}{1pt}
\tableofcontents
\noindent\rule{\textwidth}{1pt}
\vspace{10pt}

\section{Introduction}
\label{sec:intro}
Spherical signals arise in geophysics, cosmology, directional imaging, and quantum mechanics on curved configuration spaces. Their harmonic expansion supplies discrete frequency labels, while localization requires windows transported over the sphere. Combining both gives a position--frequency description on
\begin{equation}
\Gamma=\Lambda\times\Sph,
\qquad \Lambda=\{(\ell,m):\ell\in\mathbb N_0,\ -\ell\leq m\leq\ell\}.
\end{equation}
The set $\Lambda$ labels a basis of spherical harmonics, the ``dual'' $\widehat{\mathbb S}{}^2$ of the sphere. It is not an Abelian group dual, and $\Gamma$ is not the cotangent bundle $T^*\Sph$. We therefore say ``frequency'' rather than ``momentum'' for $(\ell,m)$.

This contribution belongs to a program of covariant integral quantization on semi-discrete phase spaces \cite{gazmur22,gazmur23,gazhabmurzlo26,murzlogaz26,Sunil2025}, built on continuous frames \cite{bergaz14,aag14}. Position--frequency analysis on spheres was introduced by Torr\'esani \cite{Torresani}. In signal processing, the spatially localized spherical harmonic transform (SLSHT) and its directional version \cite{slsht,dslsht} implement windowed transforms of the kind studied below, with fast algorithms, and spatio-spectral concentration of band-limited functions was developed in \cite{simons06}. Uncertainty principles on spheres go back to Narcowich and Ward \cite{narcward96}, with zonal and manifold versions in \cite{roslervoit97,erb10,iglewska18}, and ground-state methods for optimal uncertainty relations are well established \cite{dsw15}.\\
\\
We combine these ingredients into a single chain:
\[
\text{frame}\;\longrightarrow\;\text{covariant quantization}\;\longrightarrow\;\text{operator defects}\;\longrightarrow\;\text{optimal windows}.
\]
Each step gives the next one its meaning. Section~\ref{sec:gabor} sets up the Weyl-type operators and the Parseval frame. Section~\ref{sec:covariant} shows that matrix-valued frequency symbols give a positive, unital and exactly $\mathrm{SO}(3)$-covariant quantization (Theorem~\ref{thm:covariance}), and describes how non-negative phase-space densities produce quantum states. Section~\ref{sec:observables} computes the basic observables (Theorem~\ref{thm:observables}) and identifies two constants as exact defects of multiplicativity. Section~\ref{sec:tradeoff} minimizes these defects (Theorem~\ref{thm:tradeoff}). The variational argument there is standard in spirit. What we add is its identification with the defects of a covariant positive quantization, and a quantitative comparison with the von Mises--Fisher (vMF) windows.

\section{The spherical Gabor transform}\label{sec:gabor}
\subsection{Harmonics, rotations and Weyl-type operators}
Equip $\Sph$ with $\dd\Omega=\sin\theta\,\dd\theta\,\dd\varphi$ and let $\HH=L^2(\Sph,\dd\Omega)$, with inner product conjugate-linear in its first argument. Write $e_p=Y_{\ell m}$ for $p=(\ell,m)$, with orthonormal complex spherical harmonics in the Condon--Shortley convention \cite{DLMF}. Then
\begin{equation}
\psi=\sum_{p\in\Lambda}\widehat\psi(p)e_p,\qquad
\widehat\psi(p)=\ip{e_p}{\psi},\qquad
\sum_p e_p(\bx)\overline{e_p(\by)}=\delta_{\Sph}(\bx,\by),\label{eq:complete}
\end{equation}
the last identity holding distributionally. Let $\HH_\ell=\operatorname{span}\{Y_{\ell m}\}_{m}$, with orthogonal projector $P_\ell$. For $g\in\mathrm{SO}(3)$ set $T_g\psi(\bx)=\psi(g^{-1}\bx)$. With
\begin{equation}
T_gY_{\ell m}=\sum_{n=-\ell}^{\ell}D^\ell_{nm}(g)Y_{\ell n},\label{eq:rotation}
\end{equation}
the matrices $D^\ell(g)$ are unitary and form a representation. Let $e_3=(0,0,1)^T$ and, for $\bq=(\sin\beta\cos\alpha,\sin\beta\sin\alpha,\cos\beta)$, choose the measurable section
\begin{equation}
s(\bq)=R_3(\alpha)R_2(\beta),\qquad s(\bq)e_3=\bq,\label{eq:section}
\end{equation}
of $\mathrm{SO}(3)\to\mathrm{SO}(3)/\mathrm{SO}(2)\simeq\Sph$. It is smooth away from the poles; no global smooth section exists. For $g\in\mathrm{SO}(3)$,
\begin{equation}
h(g,\bq):=s(g\bq)^{-1}g\,s(\bq)\in\mathrm{Stab}(e_3)=\{R_3(\gamma)\},\label{eq:cocycle}
\end{equation}
and we write $\gamma(g,\bq)$ for its angle. The angular-momentum operators are $L_k=-\ii(\bx\times\nabla)_k$, with $\Ld^2=-\Delta_{\Sph}$ and $\hbar=1$, and $T_gL_kT_g^*=\sum_jg_{jk}L_j$. For each $\ell$, $\Jl$ denotes the triple of Hermitian matrices $(J^{(\ell)}_k)_{mm'}=\ip{Y_{\ell m}}{L_kY_{\ell m'}}$. Rotations and multiplication by harmonics are the two elementary operations on signals. Their composition defines the Weyl-type operators
\begin{equation}
U(p,\bq)=M_{e_p}\,T_{s(\bq)},\qquad \bigl(U(p,\bq)\phi\bigr)(\bx)=e_p(\bx)\,\phi(s(\bq)^{-1}\bx),\label{eq:weyl}
\end{equation}
where $M_u$ denotes multiplication by $u$. Since $U(p,\bq)$ is not unitary and the $U(p,\bq)$ do not close into a group, the name refers to the structure of \eqref{eq:weyl} only.

\subsection{The Parseval frame}
Let $\phi\in\HH$ with $\|\phi\|=1$ and set
\begin{equation}
a_{\bq}=T_{s(\bq)}\phi,\qquad
\eta_{p,\bq}=U(p,\bq)\phi=e_p\,a_{\bq}.\label{eq:states}
\end{equation}
We call the fiducial vector, or window, $\phi$ \emph{admissible} if
\begin{equation}
\int_{\Sph}|a_{\bq}(\bx)|^2\,\dd\Omega(\bq)=1\quad\text{for a.e. }\bx.\label{eq:admissibility}
\end{equation}
A sufficient condition is that $|\phi|$ be zonal, $|\phi(\bx)|=|v(x_3)|$, since then $|a_{\bq}(\bx)|^2=|v(\bx\cdot\bq)|^2$.

\begin{proposition}\label{prop:frame}
For admissible $\phi$, with counting measure on $\Lambda$ and area measure on $\Sph$,
\begin{equation}
\sum_p\int_{\Sph}\ket{\eta_{p,\bq}}\bra{\eta_{p,\bq}}\,\dd\Omega(\bq)=\Id\label{eq:frame}
\end{equation}
weakly. More precisely, for each $\ell$,
\begin{equation}
\sum_{m=-\ell}^{\ell}\int_{\Sph}\ket{\eta_{\ell m,\bq}}\bra{\eta_{\ell m,\bq}}\,\dd\Omega(\bq)
=\int_{\Sph}M_{a_{\bq}}P_\ell M_{\overline{a_{\bq}}}\,\dd\Omega(\bq).\label{eq:frame-ell}
\end{equation}
\end{proposition}
\begin{proof}
For each fixed $\psi\in\HH$, Tonelli's theorem and admissibility give
\[
\int_{\Sph}\|\overline{a_{\bq}}\psi\|^2\,\dd\Omega(\bq)
=\int_{\Sph}|\psi(\bx)|^2\left(\int_{\Sph}|a_{\bq}(\bx)|^2\,\dd\Omega(\bq)\right)\dd\Omega(\bx)
=\|\psi\|^2.
\]
Thus $\overline{a_{\bq}}\psi\in\HH$ for a.e.\ $\bq$ (with the exceptional set allowed to depend on $\psi$), and $\sum_{m=-l}^{l}\langle\bx\ket{e_{\ell m}}\bra{e_{\ell m}}\by\rangle=P_\ell(\bx\cdot \by)$ gives \eqref{eq:frame-ell}. Summing over $\ell$ and using Parseval's theorem yields\\
$\sum_p|\ip{\eta_{p,\bq}}{\psi}|^2=\int|a_{\bq}(\bx)|^2|\psi(\bx)|^2\,\dd\Omega(\bx)$.
Tonelli's theorem and \eqref{eq:admissibility} give \eqref{eq:frame} in the quadratic-form sense, and polarization gives the weak form.
\end{proof}

\noindent For merely $L^2$ windows, the multiplication operators in \eqref{eq:frame-ell} need not be bounded. Their products and integrals are understood initially as quadratic or sesquilinear forms; the integrated forms above define bounded operators. For smooth windows the multiplication operators are bounded.\\
\\
The Gabor transform $(\mathcal L_\phi\psi)(p,\bq)=\ip{\eta_{p,\bq}}{\psi}$ is therefore an isometry $\HH\to L^2(\Gamma)$. Its range is a closed subspace with reproducing kernel $K_\phi(p,\bq;p',\bq')=\ip{\eta_{p,\bq}}{\eta_{p',\bq'}}$, and $\psi(\bx)=\sum_p\int(\mathcal L_\phi\psi)(p,\bq)\,\eta_{p,\bq}(\bx)\,\dd\Omega(\bq)$. The frame vectors are not normalized in general: $\|\eta_{p,\bq}\|^2=\int|Y_{\ell m}|^2|a_{\bq}|^2\,\dd\Omega$. This Gabor transform can be illustrated through figure \ref{varyingkappa} as a spherical Fourier windowed transform.

\section{Covariant positive quantization}\label{sec:covariant}
\subsection{Diagonal symbols are not preserved by rotations}
A scalar symbol $f(\ell,m,\bq)$ on $\Gamma$ is quantized as
\begin{equation}
A_f=\sum_p\int_{\Sph}f(p,\bq)\ket{\eta_{p,\bq}}\bra{\eta_{p,\bq}}\,\dd\Omega(\bq).\label{eq:scalarquant}
\end{equation}
This is the quantization of the diagonal matrix $F_\ell(\bq)=\operatorname{diag}_mf(\ell,m,\bq)$ in the notation of \eqref{eq:matquant} below. By \eqref{eq:rotation}, conjugation by $T_g$ transforms this symbol into $D^\ell(g)F_\ell D^\ell(g)^*$, which in general is not diagonal unless $F_\ell$ is a multiple of the identity. The class of diagonal symbols is therefore not stable under rotations. This is the structural obstruction to covariance. We do not claim that $T_gA_fT_g^*$ can never coincide with some other $A_{f'}$, which would require an analysis of the kernel of the quantization map. The natural remedy is to enlarge the symbol space to all matrices.

\subsection{Matrix-valued symbols}
Let $\mathcal S$ be the space of measurable families $F=(F_\ell)_{\ell\geq0}$ with $F_\ell(\bq)\in\operatorname{End}(\mathbb C^{2\ell+1})$, and
$\|F\|_\infty=\operatorname*{ess\,sup}_{\ell,\bq}\|F_\ell(\bq)\|_{\mathrm{op}}$.
For $\|F\|_\infty<\infty$ define, in the weak sense,
\begin{equation}
\quad A_F=\sum_{\ell\geq0}\int_{\Sph}\sum_{m,m'=-\ell}^{\ell}F_\ell(\bq)_{mm'}\,\ket{\eta_{\ell m,\bq}}\bra{\eta_{\ell m',\bq}}\,\dd\Omega(\bq).\quad\label{eq:matquant}
\end{equation}
Equivalently, with $\widetilde F_\ell(\bq)=\sum_{m,m'}F_\ell(\bq)_{mm'}\ket{e_{\ell m}}\bra{e_{\ell m'}}$ the operator on $\HH_\ell$ with matrix $F_\ell(\bq)$,
\begin{equation}
A_F\psi=\sum_\ell\int_{\Sph}a_{\bq}\,\widetilde F_\ell(\bq)\bigl(\overline{a_{\bq}}\psi\bigr)\,\dd\Omega(\bq).\label{eq:matquant-op}
\end{equation}
For $L^2$ windows, \eqref{eq:matquant-op} is interpreted weakly. The rigorous bounded-operator definition is the compression $A_F=\mathcal L_\phi^*M_F\mathcal L_\phi$ used in the proof below; boundedness of the multiplication operators $M_{a_{\bq}}$ is not assumed.

\begin{definition}\label{def:covariant}
A window $\phi$ is \emph{covariant} if, for some $k\in\mathbb Z$,
\begin{equation}
\phi(R_3(\gamma)^{-1}\bx)=e^{\ii k\gamma}\phi(\bx)\qquad\text{for all }\gamma\in\mathbb R,\ \bx\in\Sph.\label{eq:character}
\end{equation}
Equivalently, $\phi(\theta,\varphi)=w(\theta)e^{-\ii k\varphi}$. Every covariant window has zonal modulus, and hence is admissible. Real zonal windows are the case $k=0$, $w$ real.
\end{definition}

\begin{theorem}[Positivity, unitality, covariance]\label{thm:covariance}
Let $\phi$ be admissible and $F\in\mathcal S$ with $\|F\|_\infty<\infty$.
\begin{enumerate}[label=(\alph*)]
\item $A_F$ is bounded with $\|A_F\|\leq\|F\|_\infty$, and $A_F^*=A_{F^*}$, where $(F^*)_\ell=F_\ell^*$.
\item If $F_\ell(\bq)\geq0$ for a.e.\ $\bq$ and all $\ell$, then $A_F\geq0$. Moreover $A_{\Id}=\Id$, with $\Id_\ell=I_{2\ell+1}$.
\item If $\phi$ is covariant, then for every $g\in\mathrm{SO}(3)$
\begin{equation}
T_gA_FT_g^{*}=A_{F^g},\qquad
F^g_\ell(\bq)=D^\ell(g)\,F_\ell(g^{-1}\bq)\,D^\ell(g)^{*}.\label{eq:covariance}
\end{equation}
\end{enumerate}
\end{theorem}
\begin{proof}
(a) Identify $L^2(\Gamma)$ with $\bigoplus_\ell L^2(\Sph;\mathbb C^{2\ell+1})$. Then $A_F=\mathcal L_\phi^*M_F\mathcal L_\phi$, where $M_F$ acts fibrewise by $F_\ell(\bq)$ and has norm $\|F\|_\infty$. Since $\mathcal L_\phi$ is an isometry, $\|A_F\|\leq\|F\|_\infty$; and $M_F^*=M_{F^*}$.
(b) If $F\geq0$ then $M_F\geq0$, hence $\mathcal L_\phi^*M_F\mathcal L_\phi\geq0$, and $A_{\Id}=\mathcal L_\phi^*\mathcal L_\phi=\Id$.
(c) By \eqref{eq:cocycle}, $s(\bq)^{-1}g^{-1}=h(g,\bq)^{-1}s(g\bq)^{-1}$, so \eqref{eq:character} gives
\begin{equation}
T_ga_{\bq}=e^{\ii k\gamma(g,\bq)}a_{g\bq}.\label{eq:window-cov}
\end{equation}
Since $T_g$ is multiplicative on functions, \eqref{eq:rotation} gives
$T_g\eta_{\ell m,\bq}=e^{\ii k\gamma(g,\bq)}\sum_nD^\ell_{nm}(g)\,\eta_{\ell n,g\bq}$.
The phase cancels in $\ket{\cdot}\bra{\cdot}$, and therefore
\[
T_gA_FT_g^*=\sum_\ell\int\sum_{n,n'}\bigl(D^\ell(g)F_\ell(\bq)D^\ell(g)^*\bigr)_{nn'}\ket{\eta_{\ell n,g\bq}}\bra{\eta_{\ell n',g\bq}}\,\dd\Omega(\bq).
\]
The substitution $\bq\mapsto g^{-1}\bq$ leaves $\dd\Omega$ invariant and gives \eqref{eq:covariance}.
\end{proof}

Rotations act on $\mathcal S$ by $F\mapsto F^g$, preserving positivity and $\|F\|_\infty$. Thus \eqref{eq:matquant} is a unital completely positive covariant map from operator-valued functions on $\Sph$, with fibre $\operatorname{End}(\HH_\ell)$ in degree $\ell$, to $\mathcal B(\HH)$. The scalar symbols $f(\ell,\bq)$, independent of $m$, form a rotation-invariant subclass, for which \eqref{eq:covariance} reads $T_gA_fT_g^*=A_{f\circ g^{-1}}$. The symbol $m$ enters covariantly as the third component of the vector symbol $\Jl$. For unbounded symbols with $F_\ell(\bq)\geq0$ one uses the closed quadratic form $\mathfrak a_F[\psi]=\sum_\ell\int\langle(\mathcal L_\phi\psi)_\ell(\bq),F_\ell(\bq)(\mathcal L_\phi\psi)_\ell(\bq)\rangle\,\dd\Omega(\bq)$ on its natural domain; when that domain is dense, it defines a positive self-adjoint operator.

\subsection{From phase-space densities to quantum states}\label{sec:states}
By Theorem~\ref{thm:covariance}, bounded real scalar symbols give bounded self-adjoint operators, and a non-negative symbol gives a non-negative operator, with $\ip{\psi}{A_f\psi}=\sum_p\int f(p,\bq)|(\mathcal L_\phi\psi)(p,\bq)|^2\,\dd\Omega(\bq)$. To obtain a state one still has to fix the trace. Since the $\eta_{p,\bq}$ are not normalized, the condition $\sum_p\int_{\Sph}d\Omega(\bq) f(p,\bq)=1$ alone does not give $\Tr A_f=1$. For $F\geq0$, Tonelli's theorem gives
\begin{equation}
\Tr A_F=\sum_\ell\int_{\Sph}\Tr\bigl(F_\ell(\bq)G_\ell(\bq)\bigr)\,\dd\Omega(\bq),\qquad
G_\ell(\bq)_{m'm}=\ip{\eta_{\ell m',\bq}}{\eta_{\ell m,\bq}}.\label{eq:trace}
\end{equation}
For scalar symbols independent of $m$, the addition theorem $\sum_{m=-l}^{l}|Y_{\ell m}(\bx)|^2=(2\ell+1)/4\pi$ gives
\begin{equation}
\Tr A_f=\sum_{\ell\geq0}\frac{2\ell+1}{4\pi}\int_{\Sph}f(\ell,\bq)\,\dd\Omega(\bq),\label{eq:tracescalar}
\end{equation}
independently of the window. Whenever this is finite and non-zero, $\rho_f=A_f/\Tr A_f$ is a density operator, and for covariant windows $T_g\rho_fT_g^*=\rho_{f\circ g^{-1}}$. The simplest example is $f(\ell,\bq)=4\pi\,\delta_{\ell0}\,h(\bq)$ with $h\geq0$, a probability density on $\Sph$, which gives the statistical mixture of rotated windows $\rho_f=\int h(\bq)\ket{a_{\bq}}\bra{a_{\bq}}\,\dd\Omega(\bq)$.

\section{Observables and quantization defects}\label{sec:observables}
\subsection{General smooth admissible windows}
For a symbol depending only on $\bq$, \eqref{eq:matquant-op} and $\sum_\ell P_\ell=\Id$ give a multiplication operator:
\begin{equation}
A_g=M_{\bar g_\phi},\qquad
\bar g_\phi(\bx)=\int_{\Sph}g(\bq)|a_{\bq}(\bx)|^2\,\dd\Omega(\bq).\label{eq:position}
\end{equation}
Now let $\phi$ be smooth and admissible. Define the tangent vector field and the nonnegative function
\begin{equation}
\mathbf A(\bx)=-\ii\int_{\Sph}a_{\bq}(\bx)\nabla\overline{a_{\bq}(\bx)}\,\dd\Omega(\bq),\qquad
\mathcal E(\bx)=\int_{\Sph}|\nabla a_{\bq}(\bx)|^2\,\dd\Omega(\bq).\label{eq:connection}
\end{equation}
Differentiating \eqref{eq:admissibility} shows that $\mathbf A$ is real, and Cauchy--Schwarz gives $|\mathbf A|^2\leq\mathcal E$.

\begin{proposition}\label{prop:general}
For smooth admissible $\phi$, on $C^\infty(\Sph)$,
\begin{equation}
A_{J_k}=L_k+(\bx\times\mathbf A)_k,\qquad
A_{\ell(\ell+1)}=D_{\mathbf A}^*D_{\mathbf A}+V_\phi,\label{eq:general}
\end{equation}
where $D_{\mathbf A}=-\ii\nabla+\mathbf A$ and $V_\phi=\mathcal E-|\mathbf A|^2\geq0$. Here $J_k$ denotes the symbol $(J^{(\ell)}_k)_\ell$, constant in $\bq$, and $\ell(\ell+1)$ the scalar symbol $\Jl\cdot\Jl=\ell(\ell+1)I_{2\ell+1}$.
\end{proposition}
\begin{proof}
By \eqref{eq:matquant-op}, $\sum_\ell\widetilde J^{(\ell)}_k=\sum_\ell P_\ell L_kP_\ell=L_k$ on smooth functions. Since $L_k$ is a derivation, \eqref{eq:admissibility} gives $A_{J_k}\psi=\int a_{\bq}\,L_k(\overline{a_{\bq}}\psi)\,\dd\Omega(\bq)=L_k\psi+\bigl(\int a_{\bq}L_k\overline{a_{\bq}}\,\dd\Omega(\bq)\bigr)\psi$, and $\int a_{\bq}L_k\overline{a_{\bq}}\,\dd\Omega(\bq)=(\bx\times\mathbf A)_k$. Similarly, $A_{\ell(\ell+1)}\psi=\int a_{\bq}(-\Delta)(\overline{a_{\bq}}\psi)\,\dd\Omega(\bq)$. Expanding by the Leibniz rule and using $\int a_{\bq}(-\Delta)\overline{a_{\bq}}\,\dd\Omega(\bq)=\mathcal E-\ii\operatorname{div}\mathbf A$ gives \eqref{eq:general}.
\end{proof}

\subsection{Covariant windows}
\begin{lemma}\label{lem:Avanish}
If $\phi$ is smooth and covariant, then $\mathbf A\equiv0$ and $\mathcal E$ is constant, with
\begin{equation}
\mathcal E\equiv E_\phi=\|\nabla\phi\|^2=\ip{\phi}{-\Delta_{\Sph}\phi}.\label{eq:Ephi}
\end{equation}
\end{lemma}

\begin{proof}
Let $\psi(x)$ be covariant and admissible, that is $\psi(x) = e^{ik\varphi}w(\theta)$, with $k \in \mathbb{Z}$, and $\psi$ is sufficiently regular ($\psi \in H^1(\mathbb{S}^2)$). Its spherical-harmonic expansion is
\begin{equation}
    \psi = \sum_{l \geq |k|} c_l Y_{lk}, \hspace{2mm}  c_l = 2\pi N_{lk} \int_{-1}^1 dt \ w(\arccos(t)) P^k_l(t)
\end{equation}
For every $x \in \mathbb S^2$ we then have:
\begin{itemize}
    \item[(i)] 
    \begin{equation}
      I(x) := \int_0^{2\pi} \int_0^\pi da\ db \sin(b) \overline{\psi(R(a,b,0)^{-1}x)} \nabla_x\psi(R(a,b,0)^{-1}x) = 0
    \end{equation} 
    \item[(ii)]  \begin{align} E(x) := \int_0^{2\pi} \int_0^\pi & da \ db \sin(b) | \nabla_x\psi(R(a,b,0)^{-1}x)|^2 = \sum_{l \geq |k|} l(l+1) |c_l|^2 = ||\nabla\psi||^2 \\
    =& 2\pi \int_0^\pi \left[|w^\prime(\theta)|^2 +\frac{k^2|w(\theta)|^2}{\sin^2(\theta)} \right] \sin(\theta) d\theta\end{align} 
\end{itemize}
independent of x. This is shown by expanding $ \psi = \sum_{l \geq |k|} c_l Y_{lk}$ and applying the rotation operation to obtain $\psi(R^{-1}x) = \sum_lc_l\sum_{m^\prime} e^{-im^\prime a}d^l_{m^\prime m}(b) Y_{lm^\prime}(x) $. Integrating over $(a,b)$ yields $\frac{4\pi}{2l+1}\delta_{ll^\prime}\delta_{m^\prime n^\prime}$. With the gradient $\nabla_x = \hat{e}_\theta \partial_\theta +\frac{1}{\sin\theta}\hat{e}_\varphi\partial_\varphi$ we have
\begin{align}
    \nabla_x Y_{lm^\prime} = \hat{e}_\theta\partial_\theta Y_{lm^\prime}+\hat{e}_\varphi\frac{im^\prime}{\sin\theta}\partial_{\varphi} Y_{lm^\prime} \Rightarrow Y_{lm^\prime}  \nabla_x Y_{lm^\prime} = \frac{1}{2}\partial_\theta |Y_{lm^\prime}|^2 \hat{e}_\theta + \hat{e}_\varphi\frac{im^\prime}{\sin\theta}\partial_{\varphi}|Y_{lm^\prime}|^2
\end{align}
Hence
\begin{align}
    I = 4\pi \sum_{l\geq |k|} \frac{|c_l|^2}{2l+1}\left[\frac{1}{2}\partial_\theta\sum_{m\prime = -l}^l|Y_{lm^\prime}|^2 \hat{e}_\theta + \frac{i}{\sin(\theta) } \sum_{m\prime = -l}^lm^\prime|Y_{lm^\prime}|^2 \hat{e}_\varphi\right] =0.
\end{align}
Via Uns\"old's theorem, $\sum_{m\prime = -l}^lm^\prime|Y_{lm^\prime}|^2$ is a constant, and the sum $\sum_{m\prime = -l}^lm^\prime|Y_{lm^\prime}|^2$ is symmetric, causing both to vanish. We also have 
\begin{align}
    E = 4\pi \sum_{l\geq|k|} \frac{|c_l|^2}{2l+1}\sum_{m^\prime = -l}^l &\left[|\partial_\theta Y_{lm^\prime}|^2 + \frac{m^\prime}{\sin^2\theta}|Y_{lm^\prime}|^2\right] = \sum_{l\geq|k|}l(l+1) |c_l|^2\\
    &=2\pi \int_0^\pi\left[|w^\prime|^2 + \frac{k^2|w|^2}{\sin^2\theta}\right] \sin\theta d\theta = ||\nabla \psi||^2
\end{align}
making use of $\sum_m^\prime |\nabla_x Y_{lm^\prime}|^2 = \frac{l(l+1)(2l+1)}{4\pi}$, which is an extension of $\Delta \sum_{m^\prime} |Y_{lm^\prime}|^2 = 0.$ 
\end{proof}

\begin{theorem}[Exact observables for covariant windows]\label{thm:observables}
Let $\phi$ be smooth and covariant, and set $c_\phi=\ip{\phi}{x_3\phi}$. Then, on $C^\infty(\Sph)$,
\begin{equation}
\quad A_{q_j}=c_\phi x_j,\qquad A_{J_k}=L_k,\qquad A_{\ell(\ell+1)}=-\Delta_{\Sph}+E_\phi.\quad\label{eq:zonalresult}
\end{equation}
In particular, $A_m=A_{J_3}=L_z$, the triple $(A_{J_k})_k$ is a vector operator, and
\begin{equation}
A_{|\bq|^2}-\sum_{j=1}^3A_{q_j}^2=(1-c_\phi^2)\,\Id,\qquad
A_{\Jl\cdot\Jl}-\sum_{k=1}^3A_{J_k}^2=E_\phi\,\Id.\label{eq:defects}
\end{equation}
\end{theorem}
\begin{proof}
The second and third identities follow from Proposition~\ref{prop:general} and Lemma~\ref{lem:Avanish}. For the first, $|a_{\bq}(\bx)|^2=|w|^2$ evaluated at the colatitude of $s(\bq)^{-1}\bx$, which depends only on $\bx\cdot\bq$. Then \eqref{eq:position}, applied to the coordinate functions, yields a vector-valued function equivariant under rotations, hence a multiple of $\bx$. Its value at $\bx=e_3$ is $c_\phi e_3$. For \eqref{eq:defects}, use $A_1=\Id$, $\sum_jx_j^2=1$, and $\sum_kL_k^2=-\Delta$.
\end{proof}

\begin{table}[t]
\centering
\begin{tabular}{@{}llccc@{}}
\toprule
Window & $\phi(\bx)$ & $k$ & $c_\phi$ & $E_\phi$\\
\midrule
Constant & $1/\sqrt{4\pi}$ & $0$ & $0$ & $0$\\
Spherical harmonic & $Y_{\ell m}(\bx)$ & $-m$ & $0$ & $\ell(\ell+1)$\\
Tangent-Gaussian & $\propto e^{-\tan^2\theta/(2\sigma^2)}$ & $0$ & $0$ & finite\\
von Mises--Fisher & $\phi_\kappa=C_\kappa e^{\kappa x_3}$ & $0$ & $\coth2\kappa-\frac1{2\kappa}$ & $\kappa c_{\phi_\kappa}$\\
\bottomrule
\end{tabular}
\caption{Examples of smooth covariant windows, with $C_\kappa^2=\kappa/(2\pi\sinh2\kappa)$, $\kappa>0$. The squared modulus of $\phi_\kappa$ is a vMF density of concentration $2\kappa$, and $\phi_\kappa$ tends to the constant window as $\kappa\to0$.}
\label{tab:windows}
\end{table}

\begin{figure}[h]
    \centering
    \includegraphics[width=\linewidth]{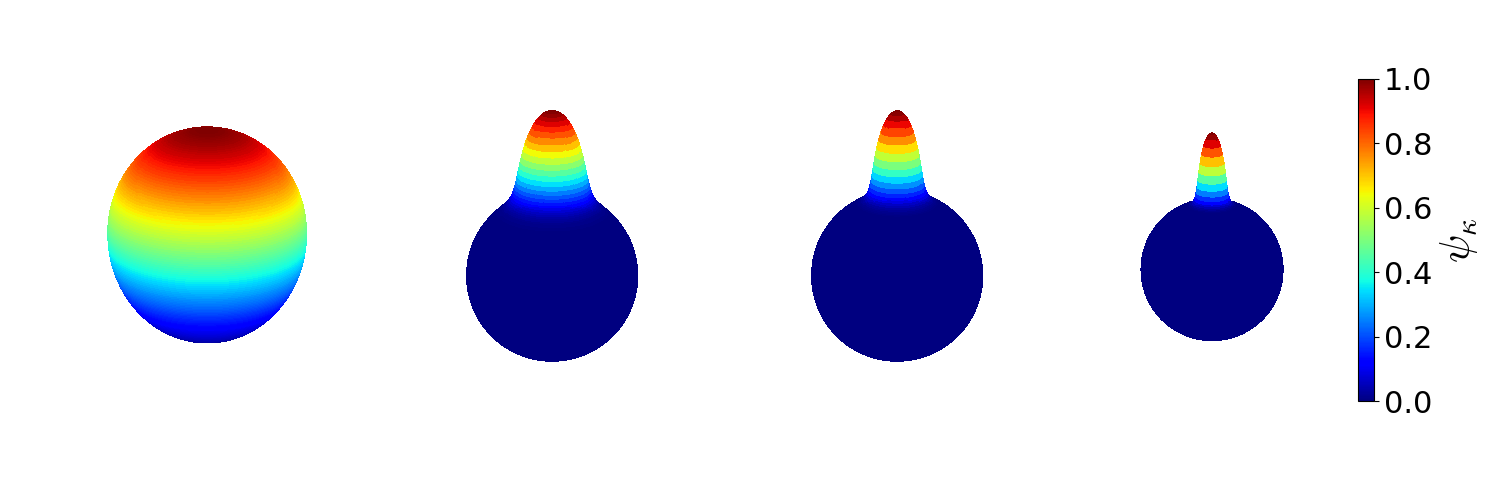}
    \caption{Each sphere shows the Von Mises kernel $\phi_{\kappa}$ centered at the azimuth of a sphere, with varying $\kappa$. As $\kappa$ grows from 1 to 100, the spread of the Von mises Kernel reduces to a minimum, creating the spike seen in the far right subfigure.}
    \label{varyingkappa}
\end{figure}

\begin{figure}[H]
    \centering
    \includegraphics[width=\linewidth]{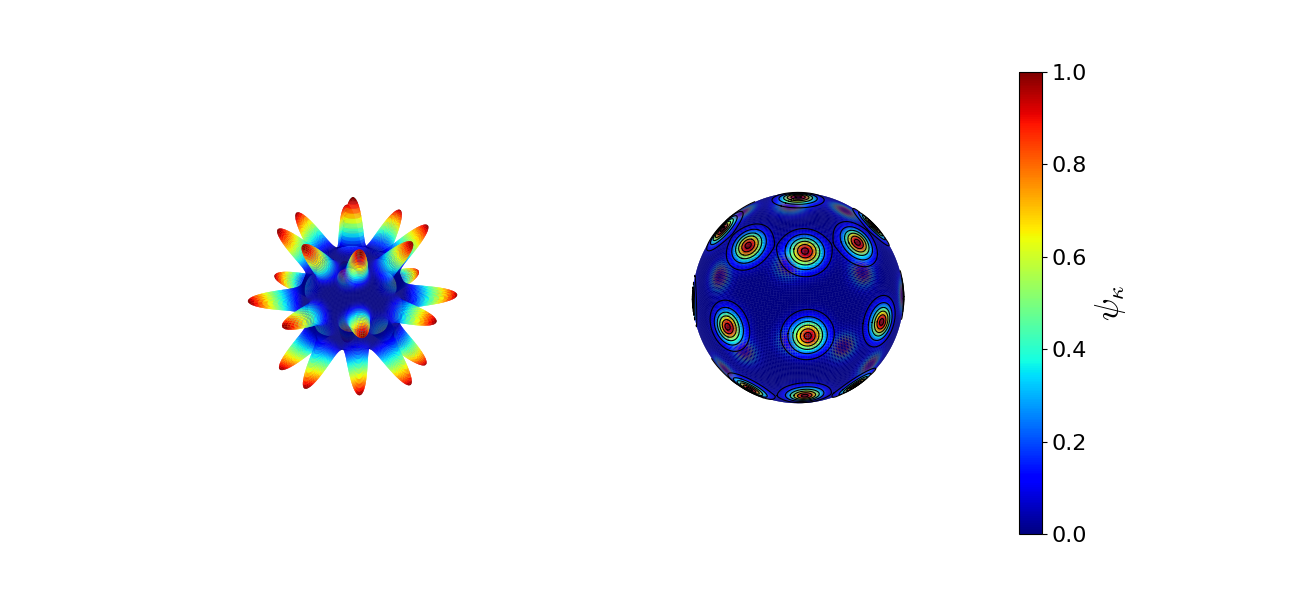}
    \caption{$\phi_{\kappa} = e^{\kappa x_3}$ summed and shifted along the azimuthal and orbital angles for $\kappa = 100$ seen on the left. The right shows the contour lines of the distribution, showing steepness and high rates of change.}
    \label{contour lines}
\end{figure}

Note that $A_{J_3}$ carries no shift by $\ip{\phi}{L_z\phi}=-k$: for $k\neq0$ the azimuthal phase of the window is averaged out by the integration over $\bq$, which is the content of $\mathbf A\equiv0$. The operator $-\Delta+E_\phi$ is self-adjoint on $H^2(\Sph)$ and essentially self-adjoint on $C^\infty(\Sph)$. Both defects in \eqref{eq:defects} are nonnegative scalars. For bounded symbols, their general positivity mechanism is the Kadison--Schwarz inequality $A_{F^*F}\geq A_F^*A_F$ for the unital completely positive map $F\mapsto\mathcal L_\phi^*M_F\mathcal L_\phi$. For the unbounded angular-momentum symbols, the stated identities and inequalities are understood on the common smooth core, or through their quadratic forms. The position defect never vanishes. The kinetic defect vanishes only for the constant window. For $k\neq0$ the azimuthal phase contributes $k^2\int|w|^2/\sin^2\theta\,\dd\Omega$ to $E_\phi$ and leaves $c_\phi$ unchanged; such windows are therefore never better than their modulus.\\
\\
Table~\ref{tab:windows} lists the windows considered in this work. It shows the use of the pair $(c_\phi,E_\phi)$ as a criterion. If $|\phi|^2$ is even under $x_3\mapsto-x_3$, as for spherical harmonics and for the tangent-Gaussian window, then $c_\phi=0$ and all position symbols $q_j$ are quantized to zero. Thus its position-smoothing kernel is antipodally symmetric and erases the first position moment. This does not in general make the full frame projectors antipodally identical: for $\phi=Y_{11}$, the rotated windows satisfy $\langle a_{\bq},\Ld a_{\bq}\rangle=\bq$, so their projectors distinguish opposite directions even though $c_\phi=0$. For a real zonal window of definite parity, by contrast, $a_{-\bq}=\pm a_{\bq}$ and the frame projectors are antipodally identical. High positive position fidelity requires $|\phi|^2$ to concentrate near the north pole as seen in figures \ref{varyingkappa} and \ref{contour lines}.
\begin{remark}\label{rem:magnetic}
Lemma~\ref{lem:Avanish} shows that window-induced magnetic potentials cannot arise within the covariant class. For a non-covariant smooth window, $\mathbf A$ in \eqref{eq:general} is a globally smooth real field on $\Sph$, so that its curvature $\dd\mathbf A^\flat$ has total flux zero. Monopole-type effects would require windows that are sections of a nontrivial line bundle over $\Sph$.
\end{remark}

\section{Optimal windows: the localization--kinetic trade-off}\label{sec:tradeoff}
By Theorem~\ref{thm:observables}, choosing a covariant window amounts to choosing the pair $(c_\phi,E_\phi)$. The question of optimal windows is thus how small $\|\nabla\phi\|^2$ can be at prescribed $\ip{\phi}{x_3\phi}$. Since the bound below holds for all normalized $\phi\in H^1(\Sph)$, we state it in that generality. For $\mu\in\mathbb R$ consider the \emph{spherical pendulum} operator
\begin{equation}
H_\mu=-\Delta_{\Sph}-\mu x_3,\qquad \lambda_0(\mu)=\inf\operatorname{spec}H_\mu,\label{eq:pendulum}
\end{equation}
self-adjoint on $H^2(\Sph)$ with compact resolvent. The reflection $x_3\mapsto-x_3$ conjugates $H_\mu$ to $H_{-\mu}$, so $\lambda_0$ is even.

\begin{lemma}\label{lem:pendulum}
For each $\mu\in\mathbb R$, $\lambda_0(\mu)$ is a simple eigenvalue with a strictly positive, smooth, zonal, normalized eigenfunction $\psi_\mu$. The function $\lambda_0$ is real-analytic and strictly concave on $\mathbb R$. The function $c(\mu):=\ip{\psi_\mu}{x_3\psi_\mu}=-\lambda_0'(\mu)$ is odd and strictly increasing, with $c(\mu)\to\pm1$ as $\mu\to\pm\infty$.
\end{lemma}
\begin{proof}
The heat semigroup on $\Sph$ is positivity improving, and $\mu x_3$ is bounded; by the Trotter product formula, so is $e^{-tH_\mu}$. Perron--Frobenius gives simplicity and a strictly positive eigenfunction. Simplicity and invariance under rotations about $e_3$ give zonality, and elliptic regularity gives smoothness. The family $\{H_\mu\}$ is analytic of type (A), so $\lambda_0$ is analytic and the Hellmann--Feynman theorem gives $\lambda_0'=-c(\mu)$. Second-order perturbation theory gives
\[
\lambda_0''(\mu)=-2\sum_{n\geq1}\frac{|\ip{\chi_n}{x_3\psi_\mu}|^2}{\lambda_n(\mu)-\lambda_0(\mu)},
\]
where $(\lambda_n(\mu),\chi_n)_{n\geq1}$ are the remaining eigenpairs. This is strictly negative because $x_3\psi_\mu$ is not a multiple of $\psi_\mu$. Hence $c$ is strictly increasing, and it is odd because $\lambda_0$ is even. For the limit, let $\mu>0$. The variational principle with the trial window $\phi_\kappa$ gives $\lambda_0(\mu)\leq E_{\phi_\kappa}-\mu c_{\phi_\kappa}$, while $\lambda_0(\mu)=\|\nabla\psi_\mu\|^2-\mu c_\psi(\mu)\geq-\mu c_\psi(\mu)$. Hence $c_\psi(\mu)\geq c_{\phi_\kappa}-E_{\phi_\kappa}/\mu$. Taking $\kappa=\sqrt\mu$ gives $c_\psi(\mu)\to1$.
\end{proof}

\begin{theorem}[Optimal windows]\label{thm:tradeoff}
Let $g=-\lambda_0$, a strictly convex, even, real-analytic function on $\mathbb R$, and let
\begin{equation}
E_*(c)=g^*(c)=\sup_{\mu\in\mathbb R}\bigl[\mu c+\lambda_0(\mu)\bigr],\qquad -1<c<1,\label{eq:legendre}
\end{equation}
be its Legendre--Fenchel conjugate. Then:
\begin{enumerate}[label=(\alph*)]
\item For every $\phi\in H^1(\Sph)$ with $\|\phi\|=1$,
\begin{equation}
\quad \|\nabla\phi\|^2\;\geq\;E_*\bigl(\ip{\phi}{x_3\phi}\bigr).\quad\label{eq:tradeoff}
\end{equation}
\item For each $c\in(-1,1)$ there is a unique $\mu(c)\in\mathbb R$ with $c(\mu(c))=c$. Equality holds in \eqref{eq:tradeoff} with $\ip{\phi}{x_3\phi}=c$ if and only if $\phi=e^{\ii\alpha}\psi_{\mu(c)}$ for some $\alpha\in\mathbb R$. In particular, the optimizer is automatically positive (up to a phase), real, zonal and smooth.
\item $E_*$ is even, real-analytic and strictly convex, with $E_*'(c)=\mu(c)$. It satisfies $E_*(c)=\tfrac32c^2+O(c^4)$ as $c\to0$, and, as $c\to1$,
\begin{equation}
\frac{1}{2(1-c)}-\frac34+O(1-c)\;\leq\;E_*(c)\;\leq\;\frac{1}{2(1-c)}-\frac12+O\bigl(e^{-1/(1-c)}\bigr).\label{eq:largec}
\end{equation}
\end{enumerate}
Consequently, for every smooth covariant window, the kinetic defect satisfies $E_\phi\geq E_*(c_\phi)$, with equality only for the pendulum ground states.
\end{theorem}
\begin{proof}
(a) For $\phi\in H^1$ and $\mu\in\mathbb R$, one has $\ip{\phi}{H_\mu\phi}=\|\nabla\phi\|^2-\mu\ip{\phi}{x_3\phi}$ in the form sense, and $\ip{\phi}{H_\mu\phi}\geq\lambda_0(\mu)$ by the variational principle. Taking the supremum over $\mu$ gives \eqref{eq:tradeoff}.
(b) Existence and uniqueness of $\mu(c)$ follow from Lemma~\ref{lem:pendulum}. The function $\mu\mapsto\mu c+\lambda_0(\mu)$ is strictly concave, with derivative $c-c(\mu)$, so its supremum is attained exactly at $\mu(c)$. If $\ip{\phi}{x_3\phi}=c$, then $\|\nabla\phi\|^2=E_*(c)$ holds if and only if $\ip{\phi}{H_{\mu(c)}\phi}=\lambda_0(\mu(c))$. By simplicity, this holds if and only if $\phi$ is a unimodular multiple of $\psi_{\mu(c)}$.
(c) Evenness follows from that of $\lambda_0$. Analyticity, strict convexity and $E_*'=(g')^{-1}=\mu(c)$ are standard for the conjugate of a strictly convex analytic function with $g'$ a bijection $\mathbb R\to(-1,1)$. For small $c$, second-order perturbation theory at $\mu=0$ involves only $Y_{10}$, with $|\ip{Y_{10}}{x_3Y_{00}}|^2=1/3$ and gap $2$. Hence $\lambda_0(\mu)=-\mu^2/6+O(\mu^4)$, whose conjugate is $\tfrac32c^2+O(c^4)$. The upper bound in \eqref{eq:largec} is $E_*(c)\leq E_{\phi_\kappa}$ at $c_{\phi_\kappa}=c$, combined with \eqref{eq:vmfexact}. The lower bound follows from Corollary~\ref{cor:NW} expanded at $c=1$.
\end{proof}

\begin{corollary}[Narcowich--Ward inequality]\label{cor:NW}
For every normalized $\phi\in H^1(\Sph)$ with $c_\phi=\ip{\phi}{x_3\phi}\neq0$,
\begin{equation}
\|\nabla\phi\|^2\cdot\frac{1-c_\phi^2}{c_\phi^2}\;>\;1.\label{eq:NW}
\end{equation}
For smooth covariant windows, the product of the two defects in \eqref{eq:defects} thus strictly exceeds $c_\phi^2$.
\end{corollary}
\begin{proof}
Put $t=x_3$ and $s=\int_{\Sph}t^2|\phi|^2\,\dd\Omega$. Since $-\Delta t=2t$ and $|\nabla t|^2=1-t^2$, weak integration by parts gives, for every normalized $\phi\in H^1(\Sph)$,
\[
c_\phi=\operatorname{Re}\int_{\Sph}\overline\phi\,\nabla t\cdot\nabla\phi\,\dd\Omega.
\]
Cauchy--Schwarz therefore yields
\[
c_\phi^2\leq\|\nabla\phi\|^2\int_{\Sph}|\phi|^2|\nabla t|^2\,\dd\Omega
=\|\nabla\phi\|^2(1-s).
\]
Moreover $s>c_\phi^2$: equality would require the probability density $|\phi|^2$ to be supported on the area-zero latitude $t=c$, which is impossible. Thus $\|\nabla\phi\|^2\geq c_\phi^2/(1-s)>c_\phi^2/(1-c_\phi^2)$.
\end{proof}

Inequality \eqref{eq:NW} is the case $\Sph$ of the spherical uncertainty principle \cite{narcward96}; see also \cite{roslervoit97,erb10,iglewska18}. Theorem~\ref{thm:tradeoff} gives the exact lower envelope instead. Within the class of real positive smooth zonal windows $\phi=v(t)$, put $\rho=2\pi v^2$. For $c\neq0$, equality in the intermediate inequality $\|\nabla\phi\|^2\geq c^2/(1-s)$ holds exactly when $v'/v$ is constant, equivalently when $\rho'/\rho$ is constant. These are precisely the vMF windows, allowing either pole as the center; the constant window is the limiting case $c=0$. This explains their good performance. Nonconstant phases can increase the kinetic energy without changing $\rho$.

\paragraph{The vMF windows.} One has (Appendix~\ref{app:comp})
\begin{equation}
c_{\phi_\kappa}=\coth2\kappa-\frac1{2\kappa},\qquad
E_{\phi_\kappa}=\kappa\coth2\kappa-\frac12=\kappa\,c_{\phi_\kappa}.\label{eq:vmfexact}
\end{equation}
Since $c_{\phi_\kappa}=1-1/(2\kappa)+O(e^{-4\kappa})$, one has $E_{\phi_\kappa}=1/(2(1-c))-1/2+O(e^{-1/(1-c)})$ as $\kappa\to\infty$, and $E_{\phi_\kappa}=\tfrac32c^2+O(c^4)$ as $\kappa\to0$. The vMF family therefore matches the optimal envelope to leading order at both ends.

\begin{figure}[h]
    \centering
    \includegraphics[width=\linewidth]{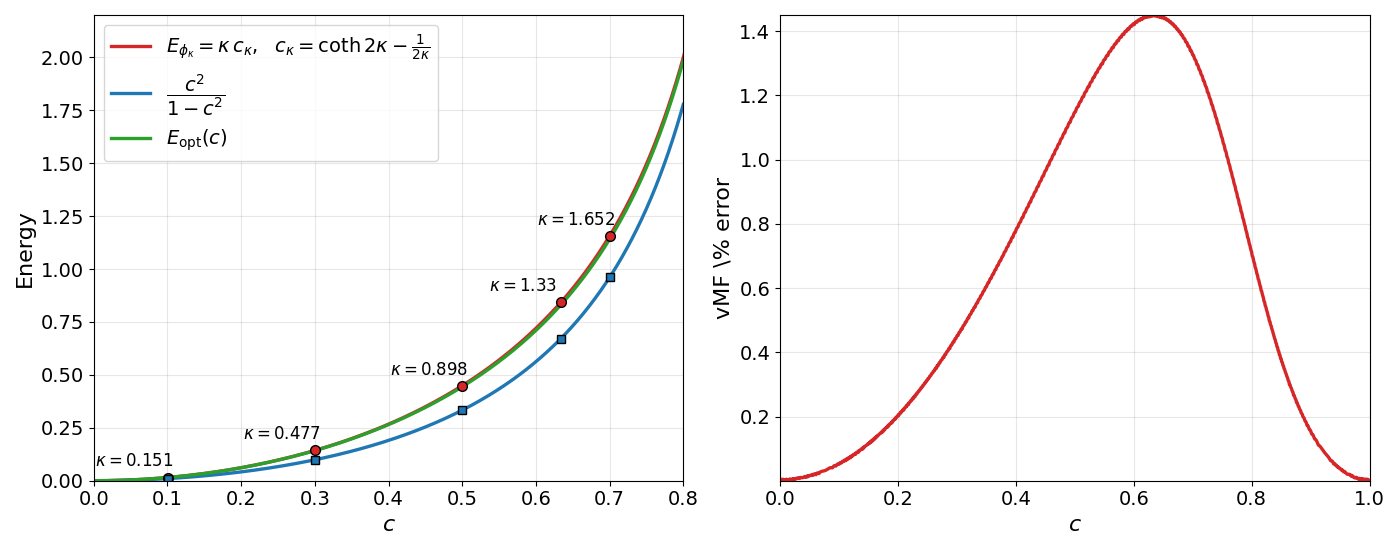}
    \caption{Left: The optimal envelope $E_*(c)$ of Theorem~\ref{thm:tradeoff}, the vMF envelope $E_{\phi_k}$, and the Narcowich--Ward bound are compared. On this scale the vMF envelope cannot be told apart from $E_*$. Right: The relative excess \%, $100* \frac{E_{\phi_k}-E_*(c)}{E_*(c)}$, of the vMF windows over the optimum is calculated via numerical methods.}
    \label{fig:tradeoff}
\end{figure}
Numerically (Table~\ref{tab:tradeoff} and Figure~\ref{fig:tradeoff}), the relative excess of the vMF windows over the optimum has a single maximum, of approximately $1.4455\%$, at $c\approx0.6341$. This is a numerical finding; we have not proved a uniform analytic bound. The data also indicate that $E_*(c)=1/(2(1-c))-1/2+o(1)$ as $c\to1$, so that the upper bound in \eqref{eq:largec} would be asymptotically exact; a proof would require a harmonic approximation of $H_\mu$ near the north pole. In practice, the vMF family is a near-optimal choice in closed form, while the pendulum ground states $\psi_\mu$, obtained from a tridiagonal eigenproblem, are the exact optimizers.

\section{Relation to existing constructions}\label{sec:literature}
The SLSHT \cite{slsht,dslsht} and the position--frequency analysis of \cite{Torresani} concern the analysis transform and its numerical implementation, and Slepian concentration \cite{simons06} optimizes band-limited functions for concentration in a region. The quantization map and the operator identities above are complementary to these works and supply an operator-theoretic criterion for selecting windows. Coherent states for a particle on $\Sph$ \cite{kr00,hallmitchell02} are labelled by points of $T^*\Sph$, realized as the complexified sphere, and provide a continuous momentum; the phase space $\Lambda\times\Sph$ used here is discrete in frequency and adapted to the spectral data of the Laplacian. Wigner--Weyl correspondences on compact Lie groups \cite{mukunda1,mukunda2} and orientation Wigner functions on $\mathrm{SO}(3)$ \cite{fisher13} are tracial and informationally complete. The positive quantization studied here is not of Stratonovich--Weyl type. The defects \eqref{eq:defects} measure the failure of multiplicativity of the unital completely positive compression; trace properties alone do not characterize these defects. Finally, optimally space-localized band-limited polynomials arise from tridiagonal eigenproblems \cite{lain07}, and ground-state methods yield optimal uncertainty regions for angular momentum \cite{dsw15}. Related work includes Goodman and Goh's study of uncertainty principles and optimality on circles and spheres.\footnote{T.~N.~T.~Goodman and S.~S.~Goh, \emph{Uncertainty principles and optimality on circles and spheres}, in \emph{Advances in Constructive Approximation}, edited by M.~Neamtu and E.~B.~Saff (Nashboro Press, 2004), pp.~207--218.} Theorem~\ref{thm:tradeoff} belongs to this family of variational results; its role here is to solve the window-selection problem posed by \eqref{eq:defects}.
\section{Conclusion}\label{sec:outlook}
As in our earlier work on semi-discrete phase spaces \cite{gazmur22,gazmur23}, quantizing functions on the phase space produces operators on the one-particle Hilbert space, and non-negative distributions on it produce quantum states. On the sphere, matrix-valued frequency symbols provide a rotation-stable extension of arbitrary diagonal frequency symbols and yield exact $\mathrm{SO}(3)$ covariance. Scalar symbols independent of $m$ already form a covariant subclass. For the basic observables considered here, the failure of multiplicativity is measured by two constants, $1-c_\phi^2$ and $E_\phi$, and the best compromise between them is reached by the pendulum ground states, with the vMF windows a close closed-form substitute.

Several directions seem natural. For non-covariant windows, Proposition~\ref{prop:general} gives position-dependent defects $V_\phi$ and a potential $\mathbf A$ with zero total flux, and one can ask for optimal windows in this larger class. The asymptotics \eqref{eq:largec} suggest precise semiclassical statements for $\phi_\kappa$ as $\kappa\to\infty$. Weighted quantizations, Wigner-type transforms, and the extension to higher-dimensional spheres, with special attention to $\mathbb S^3$, remain to be developed. Finally, the criterion of Section~\ref{sec:tradeoff} applies directly to the window choice in spherical windowed transforms \cite{slsht,dslsht}, and a comparison of pendulum and vMF windows on geophysical or cosmological data would test its practical value. Optimality for these two operator defects does not by itself establish optimal performance for a particular signal-processing task. Applications to quantum information will also be explored.

\section*{Acknowledgements and Funding}
The authors acknowledge funding offered from Worcester Polytechnic Institute and from the University of Białystok to complete ongoing research efforts. The authors also acknowledge the use of Claude Opus 5.5 purely for numerical solutions and editing. 



\begin{appendix}
\numberwithin{equation}{section}

\section{Two elementary computations}\label{app:comp}
\paragraph{vMF window.} Let $\rho_\kappa(t)=2\pi C_\kappa^2e^{2\kappa t}$ on $[-1,1]$, that is, $\rho_\kappa(t)=\kappa e^{2\kappa t}/\sinh2\kappa$. Then
$c=\int t\rho_\kappa\,\dd t=\coth2\kappa-1/(2\kappa)$. Since $v'=\kappa v$,
$E=\kappa^2\int(1-t^2)\rho_\kappa\,\dd t$. Since $\rho_\kappa'=2\kappa\rho_\kappa$, integration by parts in $\int(1-t^2)\rho_\kappa'\,\dd t=2c$ gives $\int(1-t^2)\rho_\kappa\,\dd t=c/\kappa$, hence $E=\kappa c$. This is \eqref{eq:vmfexact}.

\begin{table}[ht]
\centering
\begin{tabular}{rrrrrrr}
\hline
$c$ & $\mu_{\mathrm{opt}}$ & $E_*(c)$ & $\kappa$ & $E_{\phi_\kappa}$ & $\frac{c^2}{1-c^2}$ & Excess (\%) \\
\hline
0.10 & 0.3033    & 0.0151  & 0.1509 & 0.0151  & 0.0101  & 0.0500 \\
0.25 & 0.8068    & 0.0972  & 0.3899 & 0.0975  & 0.0667  & 0.3112 \\
0.55 & 2.6312    & 0.5631  & 1.0372 & 0.5705  & 0.4337  & 1.3071 \\
0.65 & 4.2265    & 0.8963  & 1.3988 & 0.9092  & 0.7316  & 1.4391 \\
0.78 & 10.4267   & 1.7559  & 2.2704 & 1.7709  & 1.5536  & 0.8530 \\
0.89 & 41.3974   & 4.0379  & 4.5455 & 4.0455  & 3.8100  & 0.1862 \\
0.99 & 5000.0635 & 49.4994 & 50.0000 & 49.5000 & 49.2513 & 0.0013 \\
\hline
\end{tabular}
\caption{For given values of c, optimal $\mu$, optimal window $E_*(c)$ and vMF energies, Narcowich-Ward lower bound, and percentage excess relative to $E_c$ are each numerically simulated. This is done through the trdiagonilization of $H_\mu$ as seen below.}
\label{tab:tradeoff}
\end{table}
\paragraph{Zonal matrix of $H_\mu$.} On $\operatorname{span}\{Y_{\ell0}\}$, $-\Delta$ is diagonal with entries $\ell(\ell+1)$. By the recurrence $(2\ell+1)tP_\ell=(\ell+1)P_{\ell+1}+\ell P_{\ell-1}$, $x_3$ is tridiagonal with off-diagonal entries $(\ell+1)/\sqrt{(2\ell+1)(2\ell+3)}$. The ground state of the truncated matrix converges to $\psi_\mu$; Table~\ref{tab:tradeoff} uses $\ell<200$. An independent check at $c=0.99$ with truncation dimensions $50$, $100$, $200$, and $400$ gives $E_*(0.99)=49.49937026$ throughout at the displayed precision. This checks numerical stability at that point; it is not a certified uniform error bound.

\end{appendix}

\bibliography{scipost_proceedings}

\end{document}